\documentclass[%
 reprint,
 superscriptaddress,
 amsmath,amssymb,
 aps,
 prb,
]{revtex4-1}

\usepackage{graphicx}
\usepackage{dcolumn}
\usepackage{bm}
\usepackage{hyperref}

\begin{document}

\preprint{APS/123-QED}

\title{Hidden Multicritical Scaling and Fast-to-Slow Quench Crossover in Antisymmetric Quantum Phase Transitions}

\author{Kaiyuan Cao}
 \email{kycao@yzu.edu.cn}
\affiliation{College of Physics Science and Technology, Yangzhou University, Yangzhou 225009, People's Republic of China}

\author{Jian Wang}
 \email{phcwj@hotmail.com}
\affiliation{College of Physics Science and Technology, Yangzhou University, Yangzhou 225009, People's Republic of China}

\date{\today}

\begin{abstract}
  Quenching across a continuous phase transition generates topological defects governed by the KZ mechanism (KZM) at slow rates and universal saturation plateaus at fast rates, yet how these paradigms operate at chiral multicritical points with asymmetric dispersions remains unclear. Here we investigate the quench dynamics of one-dimensional quantum spin chains with Dzyaloshinsky-Moriya or three-spin interactions across triple-critical points, where the single-quasiparticle spectrum exhibits direction-dependent dynamical exponents $z_+ = 1$ ($k \to 0^+$) and $z_- = 3$ ($k \to 0^-$). Because a spatially uniform ramp excites quasiparticles exclusively in $(k, -k)$ pairs, the odd-parity spectral shifts cancel in the accessible pair-excitation gap, yielding a paired dynamical exponent $z_{\mathrm{paired}} = 1$. Consequently, the pair-production probability and defect density are insensitive to the $z_- = 3$ soft mode, exhibiting conventional scaling in both the slow-quench regime ($n_d \propto \tau_Q^{-1/2}$) and the fast-quench plateau regime ($n_d \propto \lambda_i$, with initial quench depth $\lambda_i$). In contrast, the underlying single-particle asymmetry is exposed by the branch-resolved energy densities $\mathcal{E}_\pm$, which obey $\mathcal{E}_\pm \propto \tau_Q^{-(1+z_\pm)/2}$ ($\mathcal{E}_+ \propto \tau_Q^{-1}$, $\mathcal{E}_- \propto \tau_Q^{-2}$) in slow quenches and $\mathcal{E}_\pm \propto \lambda_i^{1+z_\pm}$ ($\mathcal{E}_+ \propto \lambda_i^2$, $\mathcal{E}_- \propto \lambda_i^4$) in fast quenches. Our results establish a general mechanism decoupling pair-governed state production from branch-resolved energy scaling across both slow and fast quenches.
\end{abstract}

\maketitle


\section{Introduction}
The Kibble-Zurek mechanism (KZM) provides a foundational paradigm for understanding universal nonequilibrium dynamics across continuous phase transitions, with broad applications ranging from cosmology and superfluids to programmable quantum simulators~\cite{Kibble1976jpa, Zurek1985nature, Dziarmaga2010ap, Polkovnikov2011rmp, del2014ijmpa}. In its canonical formulation, driving a system across a critical point on a slow timescale $\tau_Q$ induces critical slowing down characterized by the equilibrium correlation-length exponent $\nu$ and dynamical exponent $z$. The resulting frozen correlation length sets a universal power-law scaling for the topological defect density, $n_d \propto \tau_Q^{-d\nu/(1+z\nu)}$ in $d$ spatial dimensions. Recently, this paradigm was significantly expanded to the regime of rapid quenches~\cite{Zeng2023prl, Chesler2015prx, Goo2021prl, Goo2022prl}: below a critical quench time $\tau_Q^{c}$, the KZM power law breaks down into a rate-independent plateau whose height and freeze-out timescale scale universally with the quench depth. Crucially, both the slow-quench KZM and its fast-quench breakdown rely on a fundamental premise---that the critical dynamics is governed by a single, isotropic dynamical exponent $z$. Yet, in a wide class of chiral magnets and non-centrosymmetric quantum matter hosting antisymmetric exchange couplings~\cite{Dzyaloshinsky1958jpcs, Moriya1960pr, Zotos1997prb, Antal1997prl, Liu2012jsm, Liu2020pre}, simultaneous breaking of spatial-inversion and time-reversal symmetries produces asymmetric excitation spectra $\lambda_k \neq \lambda_{-k}$. At multicritical points where opposite momentum branches soften with distinct dynamical exponents, $z_+ \neq z_-$, a fundamental question arises: which critical exponent governs the nonequilibrium scaling across slow and fast quenches, and how does the directional asymmetry manifest in post-quench observables?

In this work, we resolve this question by demonstrating a decoupling between pair-governed state production and branch-resolved energy scaling. Under a spatially uniform quench, momentum conservation restricts nonadiabatic excitations to $(k, -k)$ pairs, so adiabaticity breaking is governed by the accessible pair-excitation gap $\Delta_k = \varepsilon_{+k} + \varepsilon_{-k}$ rather than the single-quasiparticle dispersion $\varepsilon_{\pm k}$~\cite{Gerster2019prb, Jafari2026prr}. Because antisymmetric interactions induce odd-parity spectral shifts ($\zeta_{-k} = -\zeta_k$) that cancel identically in $\Delta_k$, the pair excitation probability $p_k$ is invariant under chiral couplings. Consequently, the characteristic momentum scale $k^*$ is universally controlled by the paired dynamical exponent $z_{\mathrm{paired}}$ in both slow and fast quenches. However, because the two members of an excited pair carry distinct energies $\varepsilon_{\pm k} \propto |k|^{z_\pm}$ at the multicritical point, resolving the post-quench energy density by momentum direction exposes the underlying single-particle criticality $z_\pm$ that remains invisible to the defect density.

We illustrate this mechanism in exactly solvable one-dimensional transverse-field Ising chains with nearest-neighbor Dzyaloshinsky-Moriya (DM)~\cite{Dzyaloshinsky1958jpcs, Moriya1960pr, Yi2019prb, Kar2018prb} or next-nearest-neighbor XZY-YZX three-spin interactions~\cite{Liu2020pre, Liu2012jsm, Lei2015pb}. Our main contributions are threefold: (i) We identify previously unreported triple-critical points at the junction of the gapped ferromagnetic, gapped paramagnetic, and gapless phases, where the single-particle spectrum exhibits asymmetric dynamical exponents $z_+ = 1$ ($k \to 0^+$) and $z_- = 3$ ($k \to 0^-$), while the paired gap closes with $z_{\mathrm{paired}} = 1$. (ii) In the slow-quench regime, we show that while the defect density follows the conventional Ising KZM scaling $n_d \propto \tau_Q^{-1/2}$ governed by $z_{\mathrm{paired}} = 1$, the branch-resolved energy densities at the triple-critical endpoint split into distinct power laws, $\mathcal{E}_\pm \propto \tau_Q^{-(1+z_\pm)/2}$, yielding $\mathcal{E}_+ \propto \tau_Q^{-1}$ and $\mathcal{E}_- \propto \tau_Q^{-2}$. (iii) In the fast-quench plateau regime, for ramps initialized at a quench depth $\lambda_i = (h_i - h_c)/h_c$ and terminated at the triple-critical point, we establish that the rate-independent plateaus scale as $n_d \propto \lambda_i$ and $\mathcal{E}_\pm \propto \lambda_i^{1+z_\pm}$ ($\mathcal{E}_+ \propto \lambda_i^2$ and $\mathcal{E}_- \propto \lambda_i^4$), unifying slow- and fast-quench scaling through $n_d \propto k^*$ and $\mathcal{E}_\pm \propto (k^*)^{1+z_\pm}$.

\section{Model and multiple criticality}
\label{sec: qpt}

The Hamiltonian of the transverse-field Ising chain with the antisymmetric Gamma interaction is given by 
\begin{equation}
    H = -\frac{1}{2}\sum_{n=1}^{N}\big( \sigma_{n}^{x}\sigma_{n+1}^{x} + h\sigma_{n}^{z} \big) + H_{\Gamma},
\end{equation}
where $\sigma_{n}^{x,y,z}$ are the Pauli matrices on the $n-$site, and $h$ denotes the external field. The antisymmetric Gamma interaction consists of two kinds of off-diagonal exchange interaction \cite{Liu2020pre},  
\begin{equation}
    \begin{split}
        H_{\Gamma} & = -\frac{1}{2}\sum_{n=1}^{N}\bigg[ \Gamma_{1}(\sigma_{n}^{x}\sigma_{n+1}^{y} -\sigma_{n}^{y}\sigma_{n+1}^{x}) \\ 
        & \qquad + \Gamma_{2}(\sigma_{n-1}^{x}\sigma_{n}^{z}\sigma_{n+1}^{y} - \sigma_{n-1}^{y}\sigma_{n}^{z}\sigma_{n+1}^{x}) \bigg],
    \end{split}
\end{equation}
where $\Gamma_{1}$ and $\Gamma_{2}$ denote the strength of nearest-neighbor and next-nearest-neighbor off-diagonal exchange interaction. The first term denotes the DM interaction, which was first proposed by Dzyaloshinsky and Moriya \cite{Dzyaloshinsky1958jpcs, Moriya1960pr} and has attracted continued interest \cite{Yi2019prb, Kar2018prb, You2014prb, Chen2021prx, Abbasi2025scip, Zhao2025npj}. The DM interaction has been proved to be a key factor in explaining the magnetic properties in $\text{LiMnPO}_{4}$ \cite{Fogh2019prb}, $\text{Ni}_{3}\text{V}_{2}\text{O}_{8}$ \cite{Kenzelmann2006prb}, $\text{MnSi}$ \cite{Dhital2017prb, Shanavas2016prb}, and $\text{CoFeB}$ \cite{Soucaille2016prb}, etc. The second term is the $\text{XZY}-\text{YZX}$-type three-site interaction, which can emerge from the nonequilibrium dynamics of the nearest-neighbor off-diagonal exchange interactions \cite{Liu2020pre, Zotos1997prb, Antal1997prl}. Both of the DM and $\text{XZY}-\text{YZX}$-type three-site interactions give rise to the antisymmetric spectrum and gapless phases \cite{Liu2012jsm, Lei2015pb, You2016prb, Mahboob2025scip}.

The system is considered because its Hamiltonian can be diagonalized exactly using the Jordan-Wigner, Fourier, and Bogoliubov transformations. Specifically, in the Nambu basis $\Psi_{k} = \big(c_{k}, c_{-k}^{\dagger}\big)^{\mathrm{T}}$, $H = \sum_{k>0}\Psi_{k}^{\dagger}\mathcal{H}_{k}\Psi_{k}$, where the Bloch Hamiltonian is in the form \cite{Derzhko200prb, Cheng2009pra, Wang2018pre}
\begin{equation}
    \mathcal{H}_{k} = \zeta_{k}\mathbb{I} + (h-\cos{k})\sigma_{z} + \sin{k}\sigma_{y},
\end{equation}
with $\zeta_{k} = 2\Gamma_{1}\sin{k} + 2\Gamma_{2}\sin{2k}$. After using the Bogoliubov transformation, we obtain a diagonal Hamiltonian in the form 
\begin{equation}
    H = \sum_{k}\varepsilon_{k}\bigg(\eta_{k}^{\dagger}\eta_{k} - \frac{1}{2}\bigg),
\end{equation}
with the single quasiparticle excitation spectrum 
\begin{equation}\label{eq:single.spectrum}
    \varepsilon_{k} = \zeta_{k} + \sqrt{(h-\cos{k})^{2}+\sin^{2}{k}}.
\end{equation}

\begin{figure}
    \centering
    \includegraphics[width=1\linewidth]{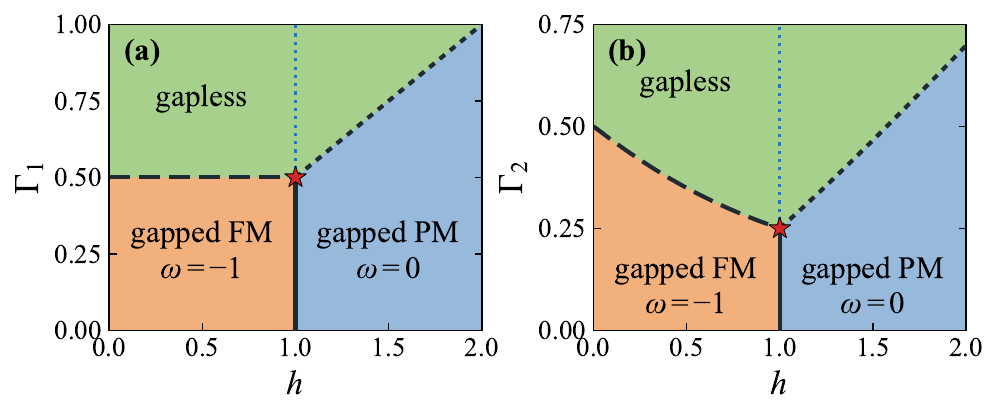}
    \caption{Phase diagrams in (a) for the system with only the DM interaction ($\Gamma_{2} = 0$), and in (b) for the system with only the three-site interaction ($\Gamma_{1} = 0$). At the triple-critical points marked by star, the single quasiparticle spectrum has antisymmetric dynamical exponents $z_{+}=1$ and $z_{-}=3$. }
    \label{fig:phase.diagram}
\end{figure}

Considering the zero-energy excitation, $\varepsilon_{k} = 0$, we obtain two phase diagrams for the system with DM and three-site interactions in Fig.~\ref{fig:phase.diagram}, respectively. Each phase characterized by the different order parameters, such as the correlation function $\langle\sigma_{\ell}^{x}\sigma_{\ell+n}^{x}\rangle$, the average magnetization $\langle\sigma_{\ell}^{z}\rangle$, and the chiral order parameter $\langle\boldsymbol{\sigma}_{\ell-1}\cdot\boldsymbol{\sigma_{\ell}}\times\boldsymbol{\sigma}_{\ell+1}\rangle$, have already been discussed \cite{Lieb1961ap, Antal1997prl, Liu2012jsm, Zhong2013cpb}. Additionally, the phase transition can also be reviewed by its topological property. For gapped phases, $|\zeta_{k}| < \sqrt{(h-\cos{k})^{2}+\sin^{2}{k}}$, the traceless Bloch Hamiltonian is off-diagonal, with $q_{k} = h-e^{ik}$ as its upper-right matrix element. The winding number counts how many times $q_{k}$ winds around the origin $(h, 0)$ as $k$ traverses the Brillouin zone, 
\begin{equation}
    \omega = \frac{1}{2\pi}\int_{-\pi}^{\pi}\partial\arg{q(k)}dk 
    = \left\{
        \begin{smallmatrix} 
            -1, & h<1, \\ 
             0, & h>1. 
        \end{smallmatrix}
    \right.
\end{equation}
In Figs.~\ref{fig:phase.diagram}~(a) and (b), the gapped FM phases ($\omega=-1$) are identified as topologically nontrivial, and the gapped PM ($\omega=0$) are topologically trivial.

\begin{figure}
    \centering
    \includegraphics[width=1\linewidth]{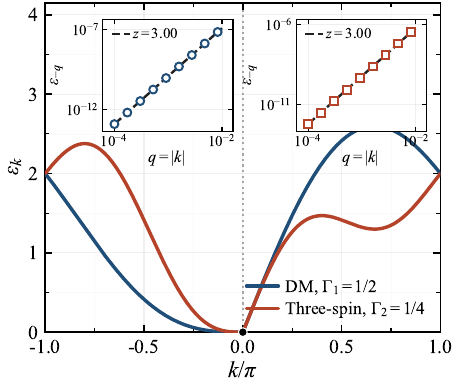}
    \caption{Single quasiparticle excitation spectra of the triple-critical points for the system with only the DM interaction, and the three-site interaction. The inset graphs shown the scaling fit ($z=3$) for the $\varepsilon_{-q}$ near $k=0$. }
    \label{fig:single.z}
\end{figure}

To set the stage for our discussion of nonequilibrium dynamics and Kibble–Zurek scaling, we now examine the critical exponents along the critical line. According to Eq.~(\ref{eq:single.spectrum}), the correlation-length exponent is exactly $\nu = 1$ upon crossing either Ising critical line by tuning $h$, which is independent of the antisymmetric interactions. In contrast, the dynamical exponent $z$ of the energy gap depends on the parameters $\Gamma_{1} (\Gamma_{2})$ and $h$. In fact, the dynamical exponent $z$ for the critical lines in Figs.~\ref{fig:phase.diagram}~(a) and (b) are already clear \cite{Antal1997prl, Liu2012jsm, Jafari2026prr}: for the solid line $z = 1$, for the dashed and dotted lines in black $z = 2$. However, the triple-critical points (red stars in Fig.~\ref{fig:phase.diagram}), to the best of our knowledge, has never been noticed yet. 

From Eq.~(\ref{eq:single.spectrum}), by taking $h = 1$ and $\Gamma_{1} = 0.5$, we have
\begin{equation}
    \varepsilon_{k}^{\mathrm{DM}} = 
    \left\{
        \begin{smallmatrix} 
            2k-\frac{5}{24}k^{3} +O(|k|^{5}), & k\rightarrow0^{+}, \\ 
            -\frac{1}{8}k^{3}+O(|k|^{5}), & k\rightarrow0^{-},
        \end{smallmatrix}
    \right.
\end{equation}
while for $h = 1$ and $\Gamma_{2} = 0.25$,
\begin{equation}
    \varepsilon_{k}^{\mathrm{XZY}-\mathrm{YZX}} =
    \left\{
        \begin{smallmatrix} 
            2k-\frac{17}{24}k^{3} +O(|k|^{5}), & k\rightarrow0^{+}, \\ 
            -\frac{5}{8}k^{3}+O(|k|^{5}), & k\rightarrow0^{-}.
        \end{smallmatrix}
    \right.
\end{equation}
Consequently, we obtain the antisymmetric dynamical exponent for the triple-critical points,
\begin{equation}\label{eq:antisym.z}
    z^{\mathrm{single}} = 
    \left\{
        \begin{smallmatrix} 
            1, & k\rightarrow0^{+}, \\ 
            3, & k\rightarrow0^{-}.
        \end{smallmatrix}
    \right.
\end{equation}
Eq.~(\ref{eq:antisym.z}) gives the dynamical critical exponent for single-quasiparticle excitations at the triple-critical point. Numerical results are shown in Fig.~\ref{fig:single.z}.
However, in the quantum spin models considered here, quasiparticles are excited in pairs, $(k, -k)$. The corresponding excitation gap is therefore given by 
\begin{equation}\label{eq:paired.excitation}
    \Delta_{k} = \varepsilon_{k} + \varepsilon_{-k} = 2\sqrt{(h-\cos{k})^{2}+\sin^{2}{k}}.
\end{equation}
In Fig.~\ref{fig:phase.diagram}, we also plot the critical lines by the blue dotted lines for the gap Eq.~(\ref{eq:paired.excitation}) vanishes. The corresponding dynamical critical exponent to the paired excitation gap is 
\begin{equation}
    z^{\mathrm{paired}} = 1.
\end{equation}

In the following, we analyze the dynamics under a linear quench to determine whether $z^{\mathrm{single}}$ or $z^{\mathrm{paired}}$ governs the Kibble–Zurek scaling of the system.

\section{Kibble-Zurek mechanics in slow quench}

\begin{figure}
    \centering
    \includegraphics[width=1\linewidth]{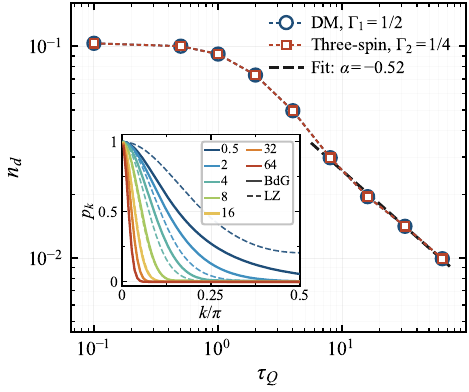}
    \caption{Defect density $n_{d}$ as a function of the quench timescale $\tau_{Q}$ in the systems with only the DM or three-spin interactions. The inset graph shows the non-adiabatic transition probability $p_{k}$, where the solid lines are obtained numerically, and the dashed lines from the Landau-Zener prediction. }
    \label{fig:dm.tri.kzm}
\end{figure}

Now, we assume a linear quench of the external field $h$, 
\begin{equation}
    h(t) = h_{i} - \frac{t}{\tau_{Q}},
\end{equation}
where $\tau_{Q}$ is the quench timescale, and the antisymmetric interactions are fixed at $\Gamma_{1}=1/2$ or $\Gamma_{2}=1/4$. Due the momentum space decoupled, each $(k, -k)$ sector evolves independently under the time-dependent Bogoliubov-de Gennes (BdG) Hamiltonian $\mathcal{H}_{k}(t)$. For a slow quench, $\tau_{Q}\gg1$, the time-dependent BdG equation can be transformed to the standard Landau-Zener form. To do so, the center of the avoided crossing is defined by $h(t_{k})=\cos{k}$, which gives $t_{k} = \tau_{Q}(h_{i}-\cos{k})$. Introducing the relative time, we have
\begin{equation}
    \mathcal{H}_{k}(s) = \zeta_{k}\mathbb{I} - \frac{s}{\tau_{Q}}\sigma_{z} + \sin{k}\sigma_{y},
\end{equation}
with the time-dependent BdG equation $i\partial_{s}{\partial s}|\psi_{k}(s)\rangle = \mathcal{H}_{k}(s)|\psi_{k}(s)\rangle$. The antisymmetric terms are proportional to the identity and shifts both instantaneous eigenvalues equally while preserving their eigenvectors. 

Write the state as $|\psi_{k}(s)\rangle = e^{-i\zeta_{k}(s-s_{i})}|\tilde{\psi}_{k}(s)\rangle$, where $s_{i}$ is the initial relative time. Consequently, we obtain
\begin{equation}\label{eq:time.bdg}
    i\frac{\partial}{\partial s}|\tilde{\psi}_{k}(s)\rangle = \bigg[-\frac{s}{\tau_{Q}}\sigma_{z} + \sin{k}\sigma_{y}\bigg]|\tilde{\psi}_{k}(s)\rangle.
\end{equation}
The resulting two-level problem has a detuning linear in $s$ and a time-independent coupling, and a fixed basis rotation brings it to the standard Landau–Zener form. Since the contribution of antisymmetric interactions enters the evolution only through a common phase $e^{-i\zeta_{k}s}$, the probability of evolving from the initial lower eigenstate into the final upper eigenstate is exactly independent of $\Gamma_{1}$ and $\Gamma_{2}$ for any fixed sweep interval. 

To test the preceding argument, Fig.~\ref{fig:dm.tri.kzm} shows the defect density $n_{d}$ as a function of the quench timescale $\tau_{Q}$ for two cases. In the first, only the DM interaction is present, with $\Gamma_{1}=1/2$. In the second, only the three-spin interaction is present, with $\Gamma_{2}=1/4$. In both cases, the transverse field is ramped linearly from $h_{i}=10$ to $h_{f}=0.5$, which crosses the triple-critical point. The two defect-density curves nearly coincide over the range of $\tau_{Q}$ shown, supporting the preceding argument. 

In the slow-quench regime, the numerical mode-resolved excitation probabilities $p_{k}$ agree with the Landau-Zener predictions (see the inset graph in Fig.~\ref{fig:dm.tri.kzm}), $p_{k}\propto\exp{[-\pi\tau_{Q}\sin^{2}{k}]}$. The defect density follows the KZ scaling $n_{d}\propto\tau_{Q}^{-1/2}$. Using the one-dimensional KZ relation $n_{d}\propto\tau_{Q}^{-\nu/(1+z\nu)}$ with the correlation-length exponent $\nu=1$, we infer a dynamical critical exponent $z=1$ for the quench dynamics. This result admits two interpretations. The dynamics may be governed by the smaller of the dynamical critical exponents associated with the excitation branches, $z_{+}=1$. Alternatively, because the quench generates excitations in $(k,-k)$ pairs, the relevant exponent may be $z^{\mathrm{paired}}$, which characterized the low-energy dispersion of paired excitation.

Further evidence for the second interpretation comes from the numerical results reported in Ref.~\onlinecite{Jafari2026prr}. The authors found that when a linear quench crosses a quantum critical point without crossing $h=1$, the defect density decays as $n_{d}\propto\tau_{Q}^{-2}$, a scaling characteristic of gapped dynamics. When the ramp crosses $h=1$, the defect density follows the conventional KZ scaling. As discussed above, $h=1$ is precisely the critical line at which the gap in the paired-excitation spectrum Eq.~(\ref{eq:paired.excitation}) closes (see the blue lines in Fig.~\ref{fig:phase.diagram}). These results support the interpretation that the dynamical critical exponent of the paired excitations, $z^{\mathrm{paired}}$, governs the KZ scaling.

The interpretation in terms of paired excitations is closely related to the concept of an accessible gap discussed in Ref.~\onlinecite{Gerster2019prb}, where the gap relevant to KZ dynamics is set by the excitations in the classical $\phi^{4}$ model. Our results show how this distinction affects the interpretation of quench scaling at a multicritical point with antisymmetric single-quasiparticle dispersions. For both the DM and three-spin interactions, the uniform transverse-field ramp couples the quasiparticle vacuum to $(k, -k)$ pair states. The interaction-induced shifts cancel in the pair excitation energy, so the gaps sampled by the ramp closes linearly in $|k|$ at $h=1$, despite the presence of a softer single-quasiparticle branch. The identification of $z^{\mathrm{paired}}=1$ thus follows from the microscopic structure of the driven transitions. This explains why the conventional $n\propto\tau_{Q}^{-1/2}$ law survives in both cases and why its applicability depends on whether the sweep closes the gap in the sector coupled by the field.

\section{Branch-resolved energy density at triple-critical points}

The paired density characterizes how many $(k, -k)$ blocks are excited, but it does not reveal how the energy of those excitations is distributed between the two quasiparticle branches. This distinction is especially important at the antisymmetric multicritical point: a uniform field ramp creates the two members of a pair with the same probability, yet their energies vanish with different powers of momentum. The branch-resolved energy densities therefore provide a way to expose the dynamical consequences of the antisymmetric single-particle spectrum that are not visible in the paired density alone.

For a ramp initialized in the high-field paramagnet, we define the energy density carried by each branch at the readout field $h_{f}$ as
\begin{equation}\label{eq:definition.branch.energy}
    \mathcal{E}_{\pm}(\tau_{Q}, h_{f}) = \frac{1}{N}\sum_{k>0}\varepsilon_{\pm k}(h_{f})p_{k} \rightarrow \frac{1}{2\pi}\int_{0}^{\pi}\varepsilon_{\pm k}(h_{f})p_{k}dk.
\end{equation}
The total energy density associated with the paired excitations is then 
\begin{equation}
    \mathcal{E}_{\mathrm{paired}} = \mathcal{E}_{+} + \mathcal{E}_{-} = \frac{1}{N}\sum_{k>0}(\varepsilon_{+k}+\varepsilon_{-k})p_{k}.
\end{equation}
The two quasiparticle in a produced pair have the same occupation probability, but need not carry the same energy. 

\begin{figure}
    \centering
    \includegraphics[width=1\linewidth]{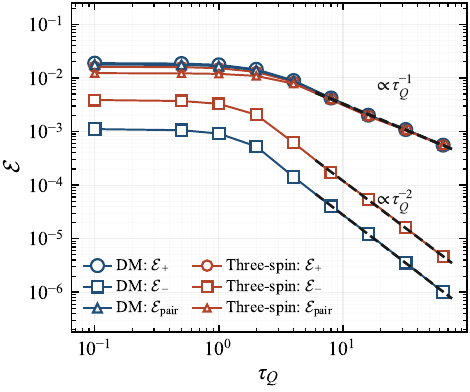}
    \caption{The energy densities of branches $\mathcal{E}_{\pm}$ and the paired excitation $\mathcal{E}_{\mathrm{paired}}$ as functions of the quench timescale $\tau_{Q}$ in the systems with only the DM or three-spin interactions. The ramp in the system with only DM interaction is from $h_{i}=10$ to $h_{f}=1$ with $\Gamma_{1}=1/2$, and that with only three-spin interaction is from $h_{i}=10$ to $h_{f}=1$ with $\Gamma_{2}=1/4$. }
    \label{fig:branch.energy}
\end{figure}

At the triple-critical point, $(h, \Gamma_{1}) = (1, 1/2)$ or $(h, \Gamma_{2}) = (1, 1/4)$, the low-momentum dispersions of the two branches are asymmetric. For $k>0$, we write
\begin{equation}
    \varepsilon_{k} = A_{+}k+O(k^{3}), \quad \varepsilon_{-k} = A_{-}k^{3} + O(k^{5}),
\end{equation}
where $A_{\pm}$ are coefficients fixed by the dispersion convention used in the model. In contrast, at the endpoint separated from the critical point, such as $h_{f}=0.5$, the low-momentum energies are generally finite; in that case, the total excitation energy simply inherits the scaling of the paired density and does not distinguish the two critical branches. We hence focus on the case of endpoint on the triple-critical point.

During a linear ramp , we have the expansions of the detuning and off-diagonal couples near $k=0$
\begin{equation}
    h(t) - \cos{k} = -\frac{s}{\tau_{Q}} + \frac{k^{2}}{2} + O(k^{4}), \quad \sin{k} = k + O(k^{3}).
\end{equation}
Introducing the scaling variables $x=k\sqrt{\tau_{Q}}$ and $u=s/\sqrt{\tau_{Q}}$, we define $X$ as a fixed dimensionless cutoff in the scaled momentum $x$. In the thermodynamic limit, we have ($dk=dx/\sqrt{\tau_{Q}}$)
\begin{eqnarray}
    \mathcal{E}_{+} &\simeq& \frac{A_{+}}{2\pi}\int_{0}^{X/\tau_{Q}}dk kp_{k} = \frac{A_{+}}{2\pi\tau_{Q}}\int_{0}^{x}dxxP(x), \\ 
    \mathcal{E}_{-} &\simeq& \frac{A_{-}}{2\pi}\int_{0}^{X/\tau_{Q}}dk k^{3}p_{k} = \frac{A_{-}}{2\pi\tau_{Q}^{2}}\int_{0}^{X}dxx^{3}P(x),
\end{eqnarray}
where $P(x)$ describes a sweep terminated at the critical field.

In general, the momentum measure contributes of $k_{*}$, and the energy of branch contributes $k_{*}^{z_{\pm}}$. The energy branch consequently behaves as
\begin{eqnarray}
    \mathcal{E}_{\pm} \propto k_{*}^{z_{\pm}} \propto \tau_{Q}^{-(1+z_{\pm})/2}.
\end{eqnarray}

Fig.~\ref{fig:branch.energy} shows the scaling of the branch-resolved energy densities and the pair-excitation energy density with $\tau_{Q}$ for systems with either DM coupling or three-spin coupling only. In the slow-quench regime, we find $\mathcal{E}_{-}\propto\tau_{Q}^{-2}$, $\mathcal{E}_{+}\propto\tau_{Q}^{-1}$, in agreement with the preceding analysis. The pair-excitation energy density scales as $\mathcal{E}_{\mathrm{paired}}\propto\tau_{Q}^{-1}$. This scaling can be understood from the pair-excitation gap, which closes linearly with momentum at $h=1$, $\Delta_{k}\propto k$. The branch-resolved energy densities provide information beyond the total excitation density: they quantify how the excitations produced during the quench populate the two energy branches and how much energy each branch carries. Their distinct scaling exponents reflect the different low-momentum dispersions of the branches, together with the momentum-space distribution of the excitations. Thus, resolving the energy density by branch reveals how the critical modes contribute to the post-quench energy budget.

\section{Fast quench scaling}

\begin{figure}
    \centering
    \includegraphics[width=1\linewidth]{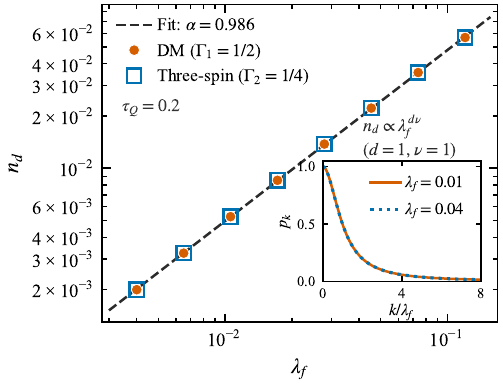}
    \caption{The defect density $n_{d}$ as a function of the finite depth $\lambda_{f} = (h_{c}-h_{f})/h_{c}$ in the systems with only the DM or three-spin interactions. The inset graph shows the non-adiabatic transition probability $p_{k}$ in the scaled momentum space, $k/\lambda_{f}$, which indicates the freeze-out momenta $k^{*}\propto\lambda_{f}$. }
    \label{fig:fast.n.scaling}
\end{figure}

So far, we have focus on slow quenches. As shown in Figs.~\ref{fig:dm.tri.kzm} and \ref{fig:branch.energy}, both the defect density and the branched-resolved energy densities approach plateaus as the timescale $\tau_{Q}$ decreases, signaling a breakdown of the KZ scaling. The inset of Fig.~\ref{fig:dm.tri.kzm} shows how this departure occurs. As $\tau_{Q}$ decreases, the excitation probabilities $p_{k}$ obtained by solving the time-dependent BdG equations deviate from the analytical LZ prediction. This breakdown of KZ scaling has attracted considerable attention in recent years \cite{Goo2021prl, Goo2022prl, Zeng2023prl, Kou2023prb, Kirkby2025prr, Xia2026nc}. 

In the fast-quench regime, the defect density becomes insensitive to $\tau_{Q}$, while the plateau height varies systematically with the quench depth \cite{Zeng2023prl}. Specifically, defining the quench depth $\lambda_{f}=(h_{c}-h_{f})/h_{c}$ in a fast quench, we have the defect density following the scaling
\begin{eqnarray}
    n_{d} \propto \lambda_{f}^{d\nu},
\end{eqnarray}
where $d$ is the dimension of the system, and $\nu$ is the correlation-length exponent. Evidently, the dynamical critical exponent $z$ does not enter the scaling of the defect density in the fast-quench regime, as it only modifies the freeze-out time, $\hat{t} = \lambda_{f}^{-z\nu}$. Consequently, in the systems with asymmetric quasiparticle excitation spectra considered here, we expect the universal one-dimensional scaling $n_{d}\propto\lambda_{f}$ to still hold. As seen in Fig.~\ref{fig:fast.n.scaling}, $n_{d}(\lambda_{f})$ follows the exponent $\alpha=1$ and remains completely blind to the cubic soft mode $z^{-}=3$ present in the single-particle spectrum.

By contrast, much similar to that in the slow-quench regime, we expect the branch-resolved energy densities to exhibit a scaling behavior distinct from that of the defect density and to be governed by the asymmetric dynamical critical exponents. Extending this energy-density scaling to the fast-quench regime, however, requires modifying the definition of the quench depth, since $\lambda_{f}$ is no longer well defined when the ramp terminates at the triple-critical point. With the final field fixed at $h_{f}=1$, a direct measure of the quench depth is given by 
\begin{equation}
    \lambda_{i} = \frac{h_{i}-h_{c}}{h_{c}}.
\end{equation}
The ramp is thus given by 
\begin{equation}
    h(t) = 1 + \lambda_{i} - \frac{t}{\tau_{Q}}, \quad 0\leq t \leq t_{f},
\end{equation}
with a total duration $\Delta t=\tau_{Q}\lambda_{i}$. In the low-momentum regime $(k\ll1)$, the effective Bloch vector $\boldsymbol{d}_{k}(h) = (0, \sin{k}, h-\cos{k})$ reduces to 
\begin{equation}
    \boldsymbol{d}_{k}(h_{i}) \approx (0, k, \lambda_{i}), \quad \boldsymbol{d}_{k}(h_{f}) \approx (0, k, k^{2}/2).
\end{equation}
A significant mismatch between the initial and final eigenstates occurs when the initial longitudinal detuning $\lambda_{i}$ competes with or dominates the transverse coupling $k$, which sets the characteristic momentum scale of the excitations to be $k^{*}\sim \lambda_{i}$.

\begin{figure}[t]
\centering
\includegraphics[width=0.92\linewidth]{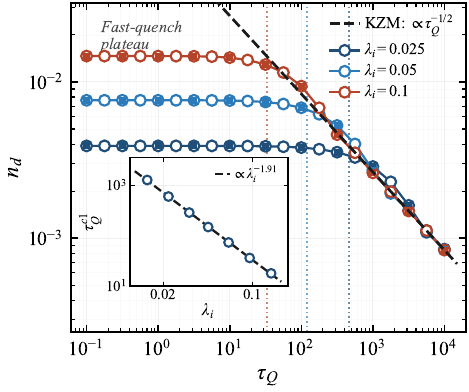}
\caption{Crossover of the defect density $n_d(\tau_Q)$ from the fast-quench plateau to the slow-quench KZM scaling $\tau_Q^{-1/2}$ for $\lambda_i = 0.025, 0.05, 0.10$ (terminating at $h_f = 1$). Open circles denote the DM model ($\Gamma_1 = 1/2$) and solid squares denote the three-spin model ($\Gamma_2 = 1/4$), confirming identical pair-production dynamics. Vertical dotted lines mark the crossover timescale $\tau_Q^{c}$. Inset: scaling of $\tau_Q^{c}$ with $\varepsilon_i$ across seven depths, yielding $\tau_Q^{c} \propto \lambda_i^{-2.00}$ in agreement with Eq.~(\ref{eq:tau_Q_c}).}
\label{fig:crossover_nd}
\end{figure}

\begin{figure}[t]
\centering
\includegraphics[width=0.92\linewidth]{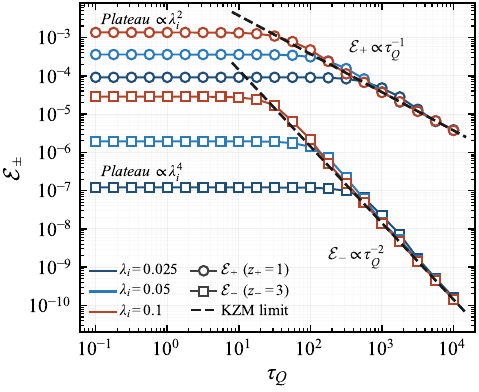}
\caption{Full-regime crossover of the branch-resolved excitation energy densities $\mathcal{E}_+$ ($z_+ = 1$) and $\mathcal{E}_-$ ($z_- = 3$) for the three-spin model at $h_f = 1$ across $\lambda_i = 0.025, 0.05, 0.10$. Dashed lines show the slow-quench KZM asymptotes $\mathcal{E}_+ \propto \tau_Q^{-1}$ and $\mathcal{E}_- \propto \tau_Q^{-2}$, while the fast-quench plateaus follow $\mathcal{E}_+\propto \lambda_i^2$ and $\mathcal{E}_- \propto \lambda_i^4$. All curves transition across the universal timescale $\tau_Q^{c} \propto \lambda_i^{-2}$.}
\label{fig:crossover_energy}
\end{figure}

For these dominant modes with $k\sim\lambda_{i}$, the paired excitation gap $\Delta_{k}(h) = 2\sqrt{(h-1)^{2}+k^{2}}$ remains of order $\mathcal{O}(\lambda_{i})$, i.e., $\Delta_{k}\sim\lambda_{i}$, throughout the ramp. Over the ramp duration $\Delta t=\tau_{Q}\lambda_{i}$, the dynamical phase accumulated by these modes is therefore of order $\Delta_{k}\Delta t\sim \tau_{Q}\lambda_{i}^{2}$. For the fast quench, we have
\begin{equation}\label{eq:tau_Q_c}
    \tau_{Q}\lambda_{i}^{2}\ll1 \Leftrightarrow \tau_{Q}\ll\tau_{Q}^{c}\sim\lambda_{i}^{-2},
\end{equation}
which is extended to the general critical quench timescale
$\tau_{Q}^{c}\propto \lambda_{i}^{-(1+z^{\mathrm{paired}}\nu)}$. In the sudden-quench limit, the plateau excitation probability is
given by
\begin{equation}
    p_{k} \simeq p_{k}^{\mathrm{sudden}} = \frac{1}{2}[1-\hat{\boldsymbol{d}}_{k}(1+\lambda_{i})\cdot\hat{\boldsymbol{d}}_{k}(1)].
\end{equation}
For $k\sim\lambda_{i}\ll1$, the excitation spectrum collapses onto a universal scaling function with the dimensionless scaling variable $x=k/\lambda_{i}$,
\begin{equation}
    p_{k}^{\mathrm{sudden}} \simeq \frac{1}{2}\bigg(1-\frac{x}{\sqrt{1+x^{2}}}\bigg) = \Phi(x).
\end{equation}
Since $\Phi(x)\rightarrow1/2$ as $x\rightarrow0$ and $\Phi(x)\simeq(4x^{2})^{-1}\rightarrow0$ for $x\gg1$, the fast-quench excitations are concentrated within the momentum $k\sim k^{*}\propto\lambda_{i}$. Consequently, the plateau defect density scales linearly with the initial quench depth,
\begin{equation}
    n_{d}=\frac{1}{2\pi}\int_{0}^{\pi}dk p_{k}\simeq\frac{\lambda_{i}}{2\pi}\int_{0}^{\infty}dx\Phi(x)\propto\lambda_{i}^{d\nu}.
\end{equation}

To evaluate the branch-resolved energy densities at the triple-critical endpoint at $h_{f}=1$, we substitute the antisymmetric low-momentum dispersions into Eq.~(\ref{eq:definition.branch.energy}), and obtain
\begin{equation}
    \mathcal{E}_{\pm}\simeq \frac{A_{\pm}\lambda_{i}^{1+z_{\pm}}}{2\pi}\int_{0}^{X}dxx^{z_{\pm}}\Phi(x)\propto \lambda_{i}^{1+z_{\pm}}.
\end{equation}
Specifically, for the linear branch ($z_{+}=1$) and the cubic branch ($z_{-}=3$), the plateau energy densities scale the quench depth as
\begin{equation}
    \mathcal{E}_{+}\propto\lambda_{i}^{2}, \quad \mathcal{E}_{-}\propto\lambda_{i}^{4},
\end{equation}
and the total pair-excitation density $\mathcal{E}_{\mathrm{paired}}\propto\lambda_{i}^{2}$.

Figure~\ref{fig:crossover_nd} and Figure~\ref{fig:crossover_energy} confirm these analytical predictions via exact numerical integration of the time-dependent Schr\"odinger equation across $\tau_Q \in [0.1, 10^4]$. In Fig.~\ref{fig:crossover_nd}, the defect densities $n_d(\tau_Q)$ for the DM and three-spin models coincide across the entire parameter range and transition cleanly from $\lambda_i$-dependent plateaus at small $\tau_Q$ to the universal $\tau_Q^{-1/2}$ KZM line at large $\tau_Q$. The inset extracts $\tau_Q^{c}$ from the intersection of the fast-quench plateau and the KZM asymptote over $\lambda_i \in [0.015, 0.140]$, confirming $\tau_Q^{c} \propto \lambda_i^{-2}$. Correspondingly, Fig.~\ref{fig:crossover_energy} illustrates the branch bifurcation of $\mathcal{E}_+$ and $\mathcal{E}_-$: each branch exhibits a distinct $\lambda_i$-dependent plateau at rapid quenches ($\lambda_i^2$ vs. $\lambda_i^4$) and a distinct KZM power law at slow quenches ($\tau_Q^{-1}$ vs. $\tau_Q^{-2}$), yet both cross over at the identical $\lambda_i$-controlled timescale $\tau_Q^{c} \propto \lambda_i^{-2}$.

\section{conclusion}

In summary, we have investigated the nonequilibrium critical dynamics across antisymmetric tricritical points in 1D quantum spin chains with DM and three-spin interactions, establishing a unified scaling framework that spans both the slow-quench KZM regime and the fast-quench saturation regime. At these tricritical points, the single-quasiparticle spectrum exhibits an extreme directional asymmetry characterized by $z_+ = 1$ for positive momenta and a cubic soft mode $z_- = 3$ for negative momenta. Despite this pronounced single-particle multicriticality, we proved that any spatially uniform ramp couples the vacuum exclusively to $(k, -k)$ quasiparticle pairs, where the antisymmetric energy shifts cancel out. Consequently, the nonadiabatic transition probability $p_k$ and the resulting defect density $n_d$ are governed entirely by the paired excitation gap with $z^{\mathrm{paired}} = 1$. This pair-production constraint enforces $n_d \propto \tau_Q^{-1/2}$ in slow quenches and $n_d \propto \lambda_i^{1}$ in fast quenches initialized at depth $\lambda_i = h_i - h_c$, with the breakdown of KZM occurring at a universal crossover timescale $\tau_Q^{c} \propto \lambda_i^{-2}$.

Crucially, we demonstrated that the hidden single-particle dynamical exponents $z_\pm$ are not lost, but are instead encoded in the branch-resolved energy densities $\mathcal{E}_\pm$ evaluated at the tricritical point. Because the two members of an excited $(k, -k)$ pair share the same occupation probability $p_k$ yet carry asymmetric dispersions $\lambda_{\pm k} \propto |k|^{z_\pm}$, the post-quench energy budget bifurcates into distinct scaling laws for the two directions. As the quench rate is varied across the critical timescale $\tau_Q^{c} \propto \lambda_i^{-2}$, the hard-mode branch ($z_+ = 1$) crosses over from a fast-quench plateau $\mathcal{E}_+ \propto \lambda_i^{2}$ to a slow-quench decay $\mathcal{E}_+ \propto \tau_Q^{-1}$, whereas the soft-mode branch ($z_- = 3$) crosses over from $\mathcal{E}_- \propto \lambda_i^{4}$ to $\mathcal{E}_- \propto \tau_Q^{-2}$. 

Our results reveal that in systems with broken inversion and time-reversal symmetries, conventional defect counting is insufficient to characterize nonequilibrium criticality. By disentangling the paired dynamical exponent $z_{\mathrm{paired}}$ that controls the freeze-out length scale from the single-particle exponents $z_\pm$ that govern observable expectation values, our work opens a new avenue for probing hidden multicriticality in noncentrosymmetric quantum matter. Extending this branch-resolved scaling framework to nonintegrable chiral spin chains, higher-dimensional topological superfluids, and open quantum systems with dissipative chiral transport represents a promising direction for future theoretical and experimental exploration.

\begin{acknowledgments}
  K.C. was funded by the National Natural Science Foundation of China (Grants No.~12605047), Basic Research Program of Jiangsu (Grant No.~BK20250886) and Basic Research Program of Yangzhou (Grant No.~YZ2025132). J.W. was supported by the National Natural Science Foundation of China (Grant No. 11875047).
\end{acknowledgments}

\appendix

\bibliography{reference}

\end{document}